\documentclass[a4paper,11pt]{article}
\pdfoutput=1
\usepackage{jinstpub}

\usepackage{lineno}

\usepackage[normalem]{ulem}
\usepackage{color}
\definecolor{blue}{rgb}{0,0,1}
\definecolor{red}{rgb}{1,0,0}

\usepackage{upgreek}

\usepackage{multirow}
\usepackage{makecell}

\begin{document}

\title{\boldmath High two-track resolution TPC concept:
  the Long-Target Tracker of the NA61/SHINE experiment at CERN}

\author[a,b]{Rich\'ard L\'aszl\'o Nagy,}
\author[c,d]{Kyle Keefer Allison,}
\author[a]{Gerg\H{o} Hamar,}
\author[a,*]{Andr\'as L\'aszl\'o,}
\author[c]{Alysia Diane Marino,}
\author[f]{Yoshikazu Nagai,}
\author[e,f]{Piotr Podlaski,}
\author[a,b]{Barnabas P\'orfy,}
\author[c]{Eric D.\ Zimmerman,}
\author[g]{Oleksandr Vitiuk,}
\author[a]{Dezs\H{o} Varga}

\affiliation[a]{HUN-REN Wigner Research Centre for Physics, Budapest, Hungary}
\affiliation[b]{E\"otv\"os University, Budapest, Hungary}
\affiliation[c]{University of Colorado Boulder, Boulder, USA}
\affiliation[d]{Currently under different affiliation}
\affiliation[e]{University of Warsaw, Warsaw, Poland}
\affiliation[f]{KEK, Tsukuba, Japan}
\affiliation[g]{University of Wroc\l{}aw, Wroc\l{}aw, Poland}
\affiliation[*]{Corresponding author.}

\emailAdd{
  nagy.richard@wigner.hu,
  kylekallison@gmail.com,
  hamar.gergo@wigner.hu,
  laszlo.andras@wigner.hu,
  amarino@colorado.edu,
  ynagai@post.kek.jp,
  piotr.podlaski@cern.ch,
  porfy.barnabas@wigner.hu,
  edz@colorado.edu,
  oleksandr.vitiuk@cern.ch,
  varga.dezso@wigner.hu
}

\abstract{
This paper presents the Long-Target Tracker (LTT) detector of the NA61/SHINE experiment at the CERN SPS accelerator. The pertinent instrument was optimized for sub-millimeter two-track resolution, and tagging background particles arriving asynchronously with the event trigger. The LTT is a small volume time projection chamber (TPC), equipped with a micropattern-inspired amplification and readout plane: a so called Close-Cathode Chamber (CCC). The CCC solution allows for signal sign-compatibility with front-end electronics (FEE) meant for classical multi-wire proportional chamber (MWPC) type amplifyer stages, while providing the desired sub-millimeter two-track resolution. This solution may be applied as well in other experiments relying on FEEs originally optimized for MWPC type amplification, but seeking improvement to sub-millimeter two-track resolution similar to that of Gas Electron Multiplier (GEM) amplification.
}



\maketitle
\flushbottom

\section{Introduction}
\label{sec:introduction}

The NA61, also known as the SPS Heavy Ion and Neutrino Experiment (SHINE) \cite{abgrall2014}, is a large acceptance fixed-target hadron spectrometer experiment that recieves beam from the CERN Super Proton Synchrotron (SPS) accelerator. The original design of the core of the NA61 tracker system was mainly optimized for heavy-ion physics, and therefore lacked full tracking phase space coverage in the forward region. A coverage of this part of phase space is of particular importance to the neutrino related data taking campaigns of the NA61 physics program, which provides hadron production measurements of neutrino ancestors to long-baseline neutrino oscillation experiments, such as DUNE or T2K \cite{T2K:2011qtm,DUNE:2015lol,NA61SHINE:2015bad,NA61SHINE:2016nlf,NA61SHINE:2018rhe}.

In the long-baseline neutrino beam experiments, high intensity proton beams are projected onto a production target, where hadrons, mostly pions and kaons are produced. Using a complex system of deflection magnets and collimators, a corner of the phase space of the produced charge hadrons are selected, and are led to a decay tunnel where they produce mostly muon neutrinos via their weak decay channels. Due to the decay kinematics, the produced neutrino beam is relatively pure and concentrated around a tunable beam momentum. After travelling several hundred kilometers in the Earth crust, the neutrino beam is analyzed by large volume neutrino observatory-like detector complexes, called \emph{far detectors}. The neutrino oscillation parameters are estimated by comparing the observed occurence and disappearance rates of the flavors of the (anti)neutrinos. Although the initial parameters of the neutrino beams are monitored at the level of their parent hadrons via so-called \emph{near detectors}, in order to reach the design sensitivity, it is necessary to rely in addition on predictions of parent hadron fluxes. The control of systematic uncertainties are complicated by the fact that the production targets are long, typically of the order of ${\sim}100$ to ${\sim}150\,\mathrm{cm}$ long graphite rods in a typical setting, called \emph{long-targets}. In the long-target hadron reinteraction is substantial, and therefore existing measurements on usual thin targets, or using just simulations are not sufficiently reliable: the cleanest way to measure the flux of parent hadrons exiting the long-target surface per incident beam particle is directly measuring them using a replica target. This is a substantial part of the NA61/SHINE experimental program.

Due to the quite substantial longitudinal extent of the target, hadron fluxes need to be differentiated not only in terms of particle momentum and particle identity (PID), for which the existing NA61/SHINE instrumentation is quite suitable, but  also the point on  the target surface where the particle exited the target volume. Detector simulations showed, however, that upstream extrapolation toward the target surface, using the existing NA61/SHINE tracker system is a major source of systematic errors. In order to mitigate this issue, an auxiliary tracker station was necessary between the long-target and the existing NA61/SHINE tracking detectors. This paper describes the instrumentation solution for this, called the \emph{long-target tracker} (LTT).

Since the NA61/SHINE experiment extensively uses time projection chambers (TPCs) as the main tracker devices, the LTT was realized as a small volume TPC, for straightforward integration in terms of its readout electronics, and optimized development time and cost. Since the LTT was intended to be placed immediately downstream of the target, resolving track clusters with a sub-millimeter separation became necessary. In order to reach this goal, a gas amplifier layer using GEM foils combined with a plane of fine-segmented readout pads would have been an obvious choice. On the other hand, the existing TPC readout electronics were originally optimized for classical TPCs, using multi-wire proportional chamber (MWPC) readout, i.e.\ for positive signals. Therefore, the readout plane of the LTT was realized via a micropattern-technology inspired MWPC-like solution, called the \emph{Close Cathode Chamber} (CCC), \cite{varga2013}. The paper describes the development steps, the process of final parameter choices, and commissioning results for the finally built LTT.

The structure of the paper is as follows. In Section~\ref{sec:NA61ExperimentalFacility} the NA61/SHINE detector complex is detailed. In Section~\ref{sec:DesignConcepts} the design requirements and solution concept is outlined. In Section~\ref{sec:prototype} the parameter choice optimization procedure is presented. In Section~\ref{sec:ltt} the finally built LTT detector is described. In Section~\ref{sec:performance} the commissioning and performance is detailed. Section~\ref{sec:conclusion} concludes the paper.

\section{The NA61/SHINE experimental facility}
\label{sec:NA61ExperimentalFacility}

The NA61/SHINE detector is a multipurpose fixed-target large-acceptance hadron spectrometer experiment \cite{abgrall2014} operating at the CERN SPS accelerator. Its main tracker detectors are time projection chambers (TPCs), part of which is inherited from a predecessor experiment, the NA49 \cite{afanasiev1999}. The main physics goals of NA61/SHINE are: search for the critical point of strongly-interacting matter, study the onset of deconfinement in quantum chromodynamics, and to measure identified particle production spectra in hadron-nucleus collisions as reference data for long-baseline neutrino experiments and large area cosmic ray observatories.

\begin{figure}[!]
    \centering
    \includegraphics[width=0.9\linewidth]{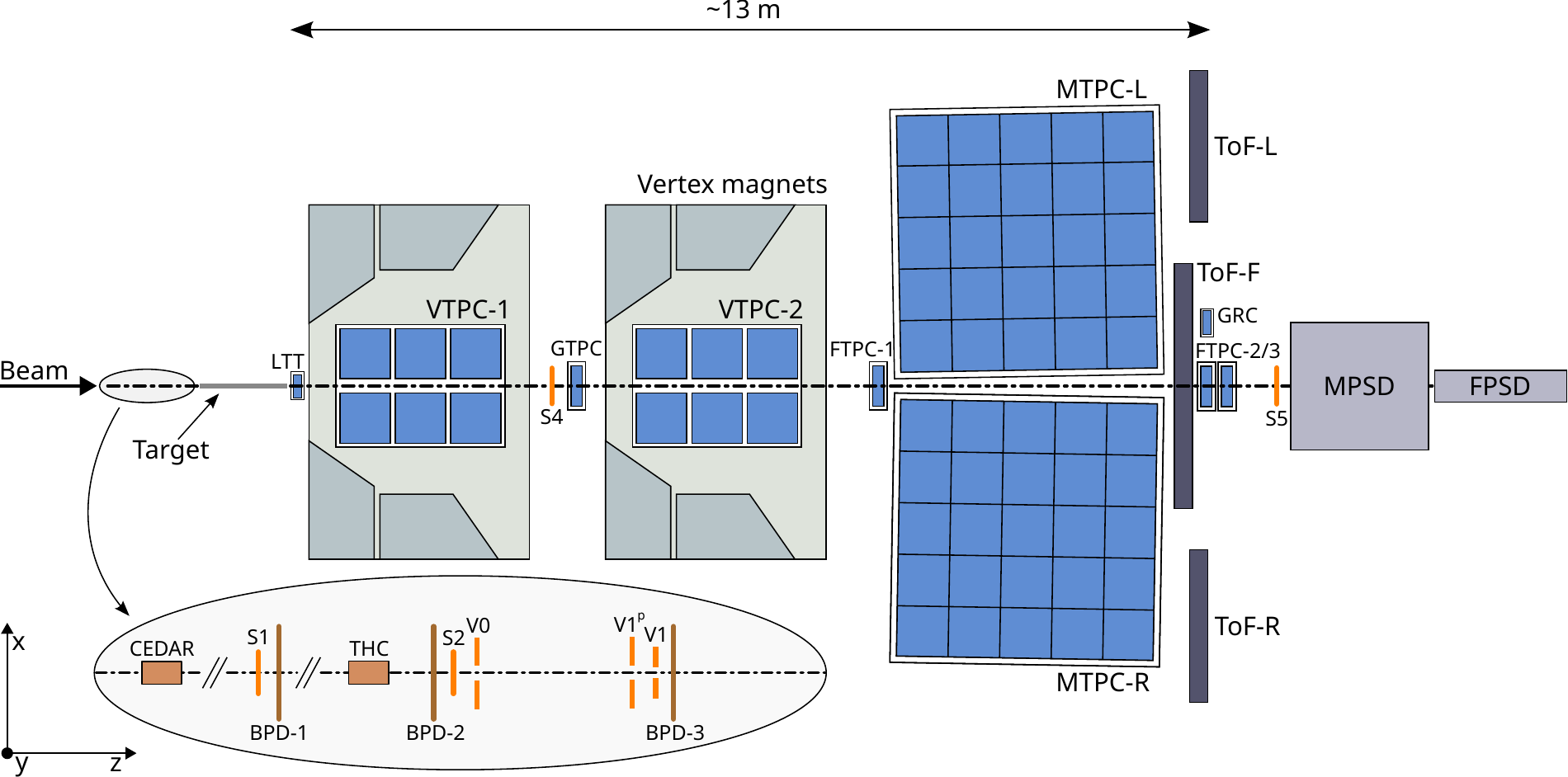}
    \caption{The NA61/SHINE (SPS Heavy Ion and Neutrino Experiment) detector configuration, during the 2023-2024 runs utilizing the long-target and the LTT detector, for the reference measurements meant for long-baseline neutrino experiments. Additional detectors displayed: Vertex TPCs (VTPC-1 \& 2), Main TPCs (MTPC-L \& R), Time-of-Flight walls (TOF-L \& R \& F), Projectile Spectator Detector (MPSD \& FPSD), along with beamline and trigger detectors and various auxiliaries.}
    \label{fig:na61-setup}
\end{figure}

The outline of the NA61/SHINE experimental complex is presented in Figure~\ref{fig:na61-setup}. Two superconducting bending magnets (Vertex-1 and Vertex-2) are responsible for particle deflection for momentum determination, with a total maximum bending power of ${\sim}9\,\mathrm{Tm}$ (up to $1.5\,\mathrm{Tesla}$ in Vertex-1 and $1.1\,\mathrm{Tesla}$ in Vertex-2). The target holder has a target-in and target-out movement capability for background estimation, and there are several types of target holders depending on application, and is placed just upstream of the Vertex-1 magnet. In heavy-ion measurement campaigns, thin targets can be placed inside a silicon vertex detector (VD) upstream of Vertex-1 for even more precise vertex determination. NA61/SHINE also has the ability to measure interactions in extended replica targets for long-baseline neutrino experiments. The tracking device (long-target tracker, LTT) described in the present paper is a tracker device precisely for the latter type of measurement scenarios, and is placed right after the extended replica target (so-called long-target), see again Figure~\ref{fig:na61-setup}. The standard tracking devices for spectrometry consists of eight large volume TPCs (total ${\sim}40\,\mathrm{m}^{3}$ and ${\sim}1\,\mathrm{m}$ drift length), capable of performing both tracking and dE/dx measurements (VTPC-1, VTPC-2, MTPC-L, MTPC-R, GTPC, FTPC-1, FTPC-2, FTPC-3). Three time-of-flight walls (ToF-L, ToF-R, ToF-F) complete the particle identification (PID) phase space coverage and enable two-dimensional separation of particle species. The ToF-F detector is a standard scintillator bar based time-of-flight detector, whereas ToF-L and ToF-R are multigap resistive plate chambers (MRPC) based. A calorimeter consisting is placed at the end of the beamline, called the Projectile Spectator Detector (PSD), which helps to estimate centrality in heavy-ion collisions. In order to achieve better shower containment, in fact the PSD consists of two adjacent parts: the larger acceptance and more upstream MPSD, plus the smaller acceptance and more forward FPSD. Upstream of the target region, a set of scintillator and Cherenkov detectors serves as beam and beam PID trigger. Between VTPC-1 and GTPC on the beamline, a small plastic scintillator of $1\,\mathrm{cm}$ diameter serves as an interaction trigger in most collision types. In some applications, the interaction trigger is defined instead by a similar scintillator, but more downstream, called S5.

The pre-existing large volume NA61 TPCs (the Vertex TPCs and Main TPCs) were designed primarily to meet the experimental needs of the heavy-ion program of the NA49 and later the NA61/SHINE experiment. The Vertex TPCs (VTPC-1 and VTPC-2) sit in the vertex magnets and each provide 72 position measurement planes in order to determine track momentum. They are not instrumented along the beamline due to the high deposited ionization energy of charged ion fragments and delta electrons in this region. The Main TPCs (MTPC-L and MTPC-R) provide further 90 measurement planes for tracks, enabling particle identification via $\mathrm{d}E/\mathrm{d}
x$ and increasing the tracking lever arm for more accurate momentum estimate. The forward chambers Gap TPC (GTPC), and the Forward TPCs (FTPC-1, FTPC-2, FTPC-3) were added in order to improve forward acceptance, momentum and vertex resolution, as well as forward $\mathrm{d}E/\mathrm{d}
x$ capability. These include 63 tracking planes, and the GTPC as well as the FTPC-1 are removable, for heavy-ion runs, whereas FTPC-2 and FTPC-3 are fixed but filled with helium gas when disabled. The pertinent forward chambers are designed with alternating direction drift fields (so-called \emph{tandem-TPC} concept \cite{ftpc2020}) in order to mitigate the background coming from particles (so-called \emph{out-of-time} particles) not synchronous to the collision events. During the special data taking campaigns of the years 2023-2024 using the so-called \emph{long-target} for the neutrino physics related reference data collection, the necessity for a tracking station just downstream of the target arose. The present paper describes that tracking detector, the \emph{long-target tracker} (LTT), see again Figure~\ref{fig:na61-setup} for its positioning within the experiment.

\section{The LTT design requirements and solution concept}
\label{sec:DesignConcepts}

A key part of the experimental program of the NA61/SHINE are measurements of identified hadron production spectra, as reference data for long-baseline neutrino beam experiments. In order to minimize model dependence, replicas of long-baseline neutrino experiment production targets are used, which are typically ${\sim}1$ to ${\sim}1.5\,\mathrm{m}$ long and ${\sim}2\,\mathrm{cm}$ diameter graphite target rods. In these measurement scenarios, the net hadron yields per incident beam particle are the objects of interest, not the hadron production per single collision. That is because hadronic reinteraction in the target material is substantial. As such, there is no single collision vertex in the long-target, rather the tracks need to be extrapolated upstream to the target cylinder surface. Simulations showed that for a sufficiently accurate upstream extrapolation, a tracking station is needed just downstream of the target rod and upstream of the Vertex TPCs. Due to the strong forward Lorentz boost because of the fixed-target setting, and because of the relatively large particle production yield (${\sim}30$ hadrons per $10\times10\,\mathrm{cm}$ forward area, per incident beam particle), the spatial separation between particles was of concern. Simulations showed that a millimeter two-particle resolution would be needed for the tracking station to serve its intended purpose. This gave the requirement that the track cluster size should be just below a millimeter or smaller.

For the pertinent station, a silicon-based solid state tracker was not an option, in order to keep the budget and the readout integration R\&D time in a reasonable range. Since NA61/SHINE applies TPC chambers as the main tracker devices, a straightforward standard option would be a small volume, of the order of ${\sim}10\times10\times10\,\mathrm{cm}$, TPC chamber read out by a GEM-based gas amplification end plate, with a pad width slightly below a millimeter. That would keep the chamber R\&D time at an appropriate minimum, while providing the sought-after cluster size. The existing NA61/SHINE TPC readout FEEs originally used by ALICE \cite{alice2010}, however, were optimized for standard MWPC-based gas amplification station, and as such only had dynamic range for positive-sign signals. Due to these constraints, the gas amplification was solved by a specific micropattern-inspired solution: via the so-called \emph{close cathode chamber} (CCC), \cite{varga2013}. This technology is based on the idea of a classic MWPC, but with the wire plane positioned at sub-millimeter distance from the pad plane. In order to address gain homogeneity issues, the potentials on the field wires (FW) and the sense wires (SW) are configured such that the pad plane flatness imperfections do not give a contribution to the gain, at the first order. Due to the closeness of the SW to the pad plane, the pad response function becomes sub-millimeter, and similarly to a GEM solution, a sub-millimeter pad segmentation in terms of pad width provides the sought-after sub-millimeter track cluster width.

During the data taking campaign, the experiment intended to use a relatively high, ${\sim}20\,\mathrm{kHz}$ incident beam rate. Since the TPCs are relatively slow devices, this situation makes them prone to contamination by particle traces not associated to the trigger, i.e.\ with out-of-time tracks. Generally, if such tracks can be tagged and rejected by the reconstruction software, they do not pose a serious issue. In order to achieve this, we applied the \emph{tandem-TPC} concept \cite{ftpc2020}, meaning that the direction of the drift field of the LTT chamber was the opposite to that of the adjacent chambers. In such situation, the traces of the out-of-time particles in the adjacent chambers drift in the opposite direction, and therefore cannot be connected as global tracks. With that solution, the out-of-time tracks do not contaminate the reconstructed global tracks.

\section{Parameter scans with prototype chamber}
\label{sec:prototype}

The LTT was designed to operate as a tracking station integrated into the NA61/SHINE detector configuration in the forward region during the DUNE prototype target campaign of the experimental facility. The primary design requirement was to provide ~1 mm two-track resolution in a high multiplicity environment due to the 150 cm length of the carbon target. Although several high granularity amplification technologies are available for gaseous tracking detectors \cite{sauli1999}, compatibility with the existing front-end electronics of the NA61/SHINE readout system, configured for positive signal processing, imposed an important constraint. For this reason, an amplification method mimicking micro-pattern detector characteristics (see Ref. \cite{varga2013}) was adopted. This design ensures compatibility with the currently deployed data acquisition system while providing spatial resolution close to micro-pattern technologies.

In conventional micro-pattern detectors, such as GEM-based systems, the multiplication of drifting electrons leads to negative induced signals on the readout pads. However, the NA61/SHINE front-end readout cards currently in operation are configured for positive signal processing. The chosen amplification method is based on closely spaced sense and field wires located immediately above the pad plane, and ensures the induced signal polarity to be compatible with the existing electronics. This configuration, however, requires careful control of the applied high voltage to avoid discharges, particularly given the 1.5 mm wire spacing and the smaller pad-to-wire distance employed, constraining the highest achievable gas gain.

Two geometrical parameters were investigated to optimize tracking performance. Pads of various lengths and widths were studied to understand how the signal amplitude and spatial resolution through charge sharing are affected by them. The main objective was precise track reconstruction rather than specific energy loss measurement, and because higher amplification risks damaging the 20 $\upmu$m sense wires with abundant particles, moderate gas gain was considered to be optimal. Furthermore, two different distances between the pad plane and the amplification wire plane, 1300 $\upmu$m and 600 $\upmu$m, were investigated. 
This gap was found to influence the spatial development of the avalanche and its distribution on the pads, and therefore, it affects both signal strength and cluster size. More specifically, the smaller gap showed lower gain but more confined clusters, with implications for achievable spatial resolution. 

The operating point in terms of high voltage applied to sense and field wires was determined thorough scans using a collimated ${}^{90}$Sr beta decaying radioactive source, since that provides beta particles mostly at the minimum ionizing (MIP) range, or only slightly above. The signal response was monitored as a function of the amplification voltage to identify when distinguishable tracks above the electronic noise level emerged, as well as the voltage region where occasional discharges began to appear. Stable operation was achieved at +1080 V applied on the sense wires and -500 V applied on the field wires. At higher sense wire voltages, the observed sparks appearing were attributed to the small wire spacing and the close proximity of the pad plane. Moreover, at more negative field wire potentials, electron ejection from the field wire surface becomes more likely. Thus, the selected operating point was a compromise between sufficient signal amplitude for reliable cluster finding for track reconstruction and safe operation without risk of discharges. 

The prototype measurements were carried out using an Ar(80\%):CO$_2$(20\%) gas mixture, which was available at the time and demonstrated stable operation and reproducible performance. Alternative gas mixtures were also considered in terms of their potential effect on drift velocity and both transverse and longitudinal diffusion for cluster development, however, the first chosen mixture already provided satisfying signal stability and cluster profile shape in the initial cosmic measurements, and was therefore retained for the prototype studies. The drift properties were validated with measurements at three different drift field settings. The experimentally determined drift velocities were found to agree with literature values within approximately 2\%, confirming the expected transport characteristics of the deployed gas under the applied conditions.

\begin{figure}[!]
    \centering
    \includegraphics[width=0.5\linewidth]{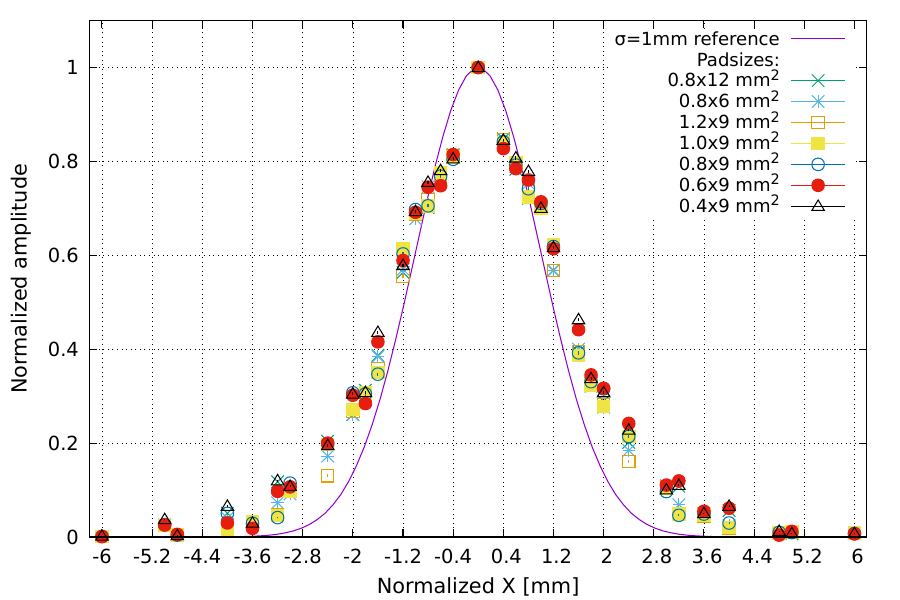}\includegraphics[width=0.5\linewidth]{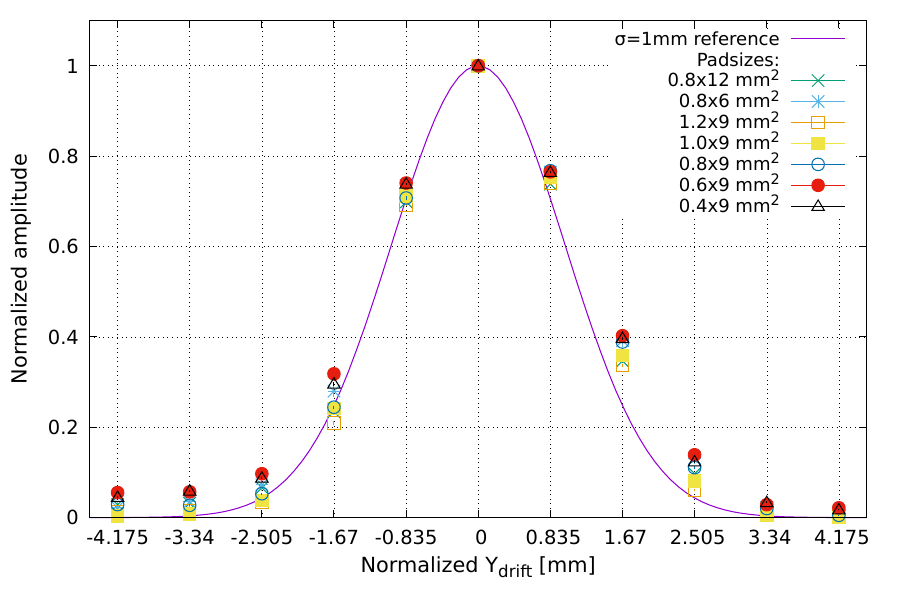}\\
    \vspace*{4mm}
    \includegraphics[width=0.5\linewidth]{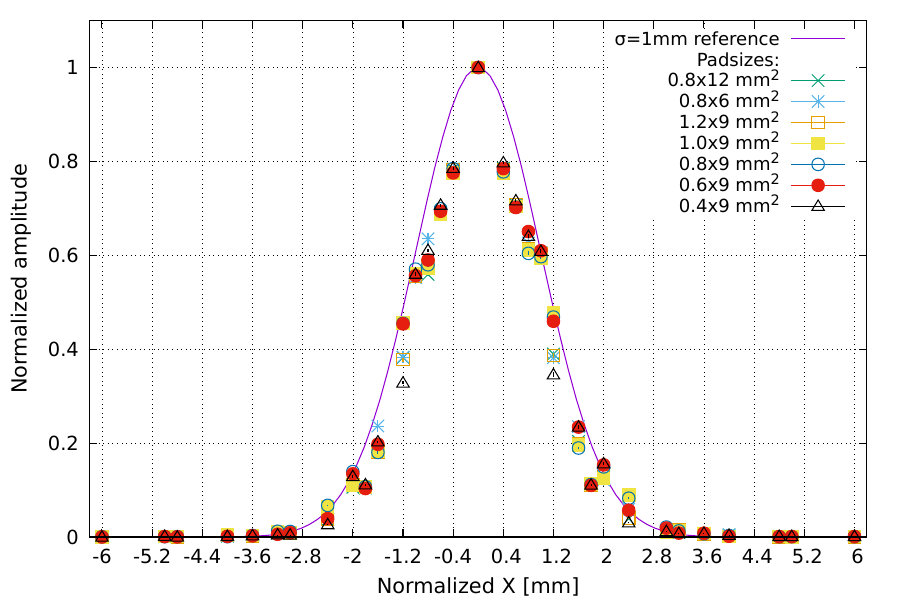}\includegraphics[width=0.5\linewidth]{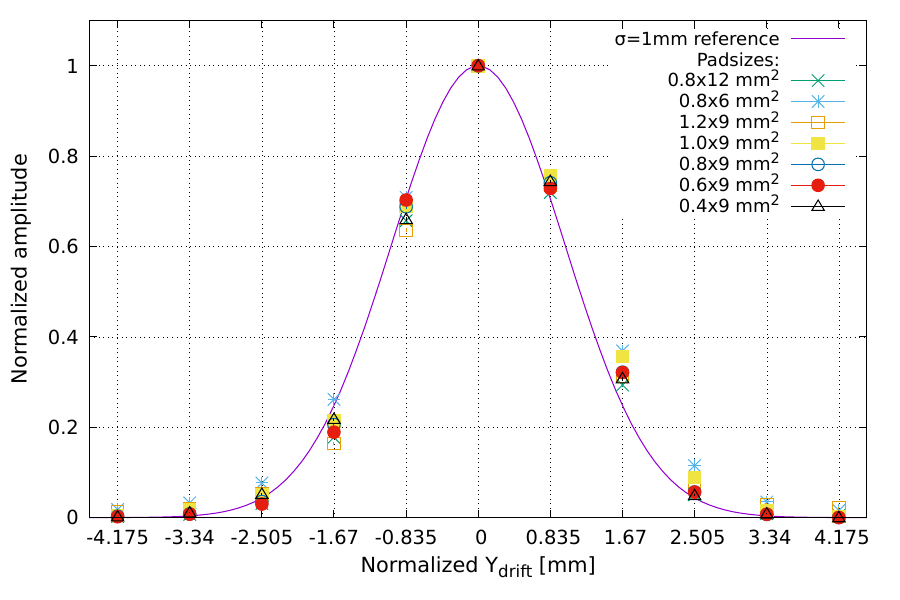}
    \caption{
    The cluster profile shapes as measured in the prototype chambers for cosmic muon (MIP) tracks.
    Top left and right panels: the pad and drift direction cluster profile shapes, in case of $1300\,\upmu\mathrm{m}$ pad-to-wire distance setting, with various pad width and length choices.
    Bottom left and right panels: the pad and drift direction cluster profile shapes, in case of $600\,\upmu\mathrm{m}$ pad-to-wire distance setting, with various pad width and length choices.
    For all cases, a $\sigma=1\,\mathrm{mm}$ Gaussian is also drawn, for reference.
    }
    \label{fig:proto}
\end{figure}

Tracking performance studies on the prototype were carried out using cosmic ray data. Since cosmic-ray particles are predominantly ultrarelativistic muons at the MIP range, they are ideal to study the detector response under expected tracking conditions. The raw data was passed through the usual reconstruction procedure: on each padrow finding islands of high amplitudes on the pad - time slice plane (cluster finding), then calculating their summary properties (clusterizing), subsequently collecting the clusters into tracks (track finding), and finally fitting tracks to those clusters (track fitting). The raw data belonging to the tracked clusters were used to calculate average cluster profile shapes. This was done in full two dimensions of each padrow plane, and also projected along the pad direction, or along the drift direction, respectively. The resulting average cluster profiles for the two pad-to-wire distances in the prototype chamber are shown in 
Fig~\ref{fig:proto}.

After prototyping, two final LTT chambers were built. The primary chamber designated to be integrated into the NA61/SHINE detector system employs 0.8 $\times$ 9 mm$^2$ pads with a pad-to-wire distance of 800 $\upmu$m, providing a good balance between spatial resolution and signal amplitude while maintaining acceptable operational stability in terms of discharges. The secondary, backup chamber uses a larger pad-to-wire gap of 1200 $\upmu$m for improved stability and signal amplitude, at the cost of reduced spatial resolution. For the backup chamber, also thicker foil was used for the field cage. In the final physics setting, the backup chamber was not needed.

\section{The LTT chamber}
\label{sec:ltt}

\begin{figure}[!]
    \centering
    \includegraphics[height=0.4\linewidth]{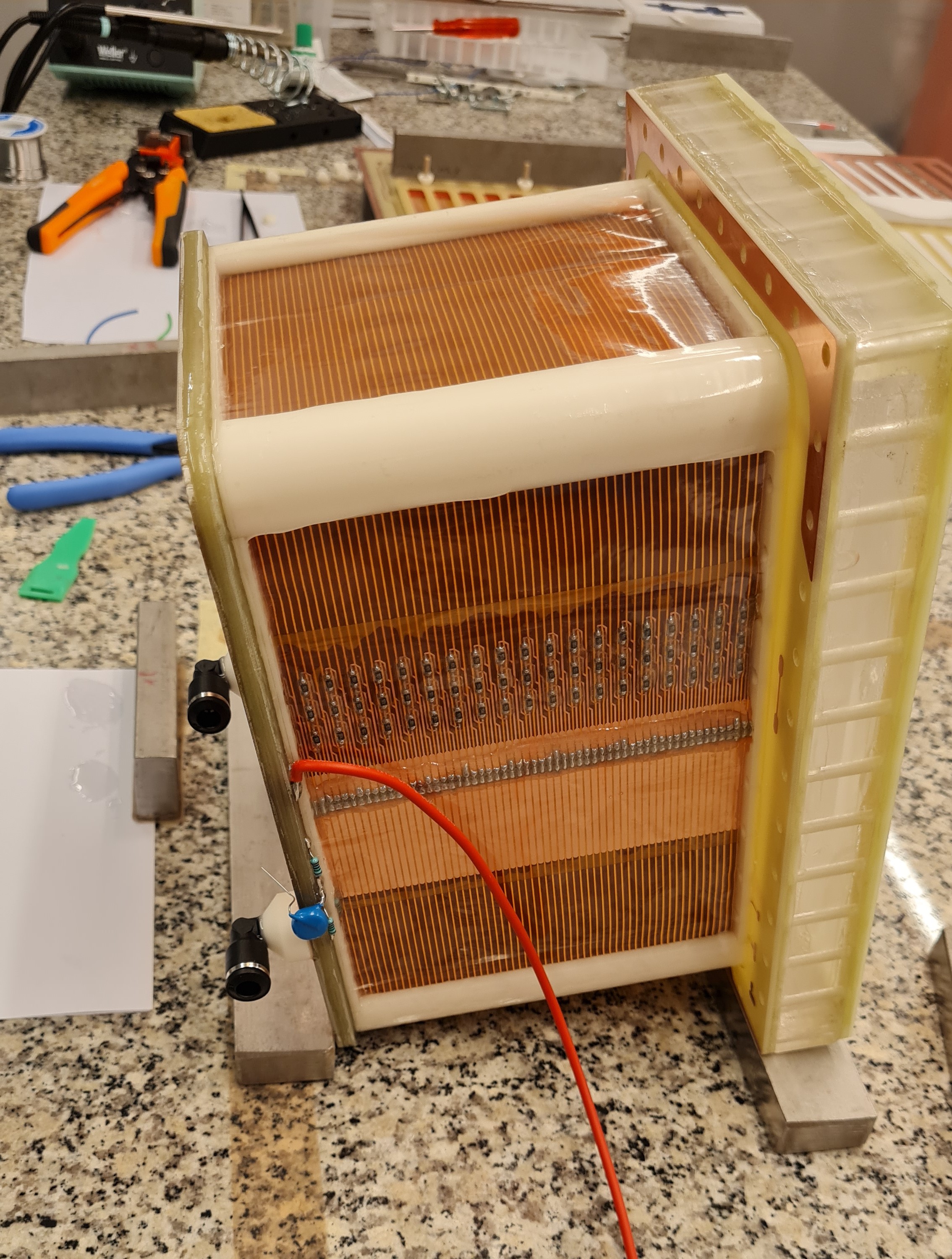}\hspace*{0.1\linewidth}
    \includegraphics[height=0.4\linewidth]{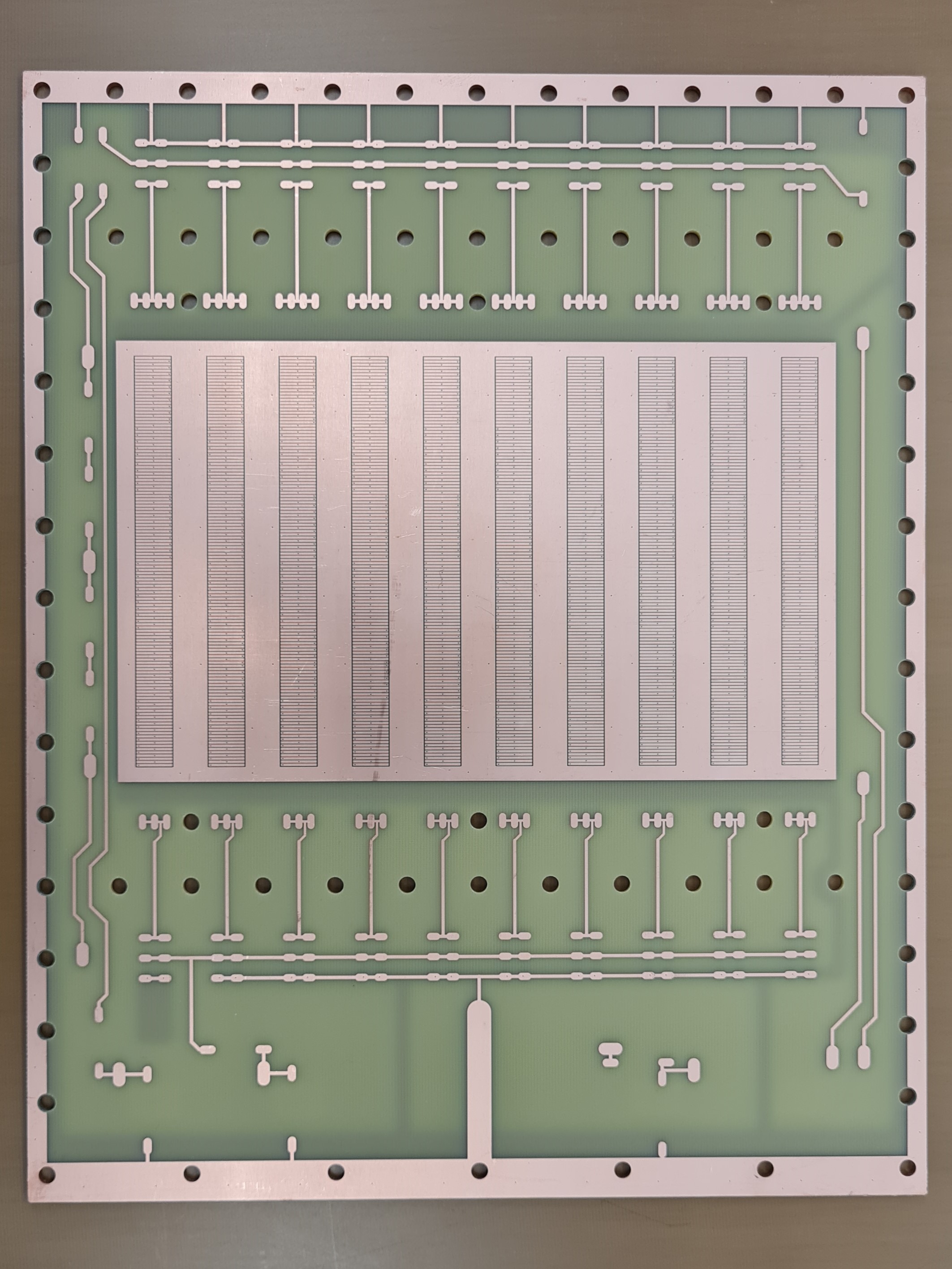}\\
    \vspace*{4mm}
    \hspace*{0.05\linewidth}\includegraphics[height=0.3\linewidth]{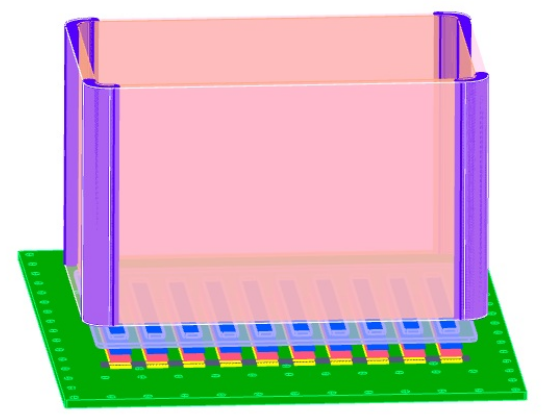}\hspace*{0.05\linewidth}
    \includegraphics[height=0.3\linewidth]{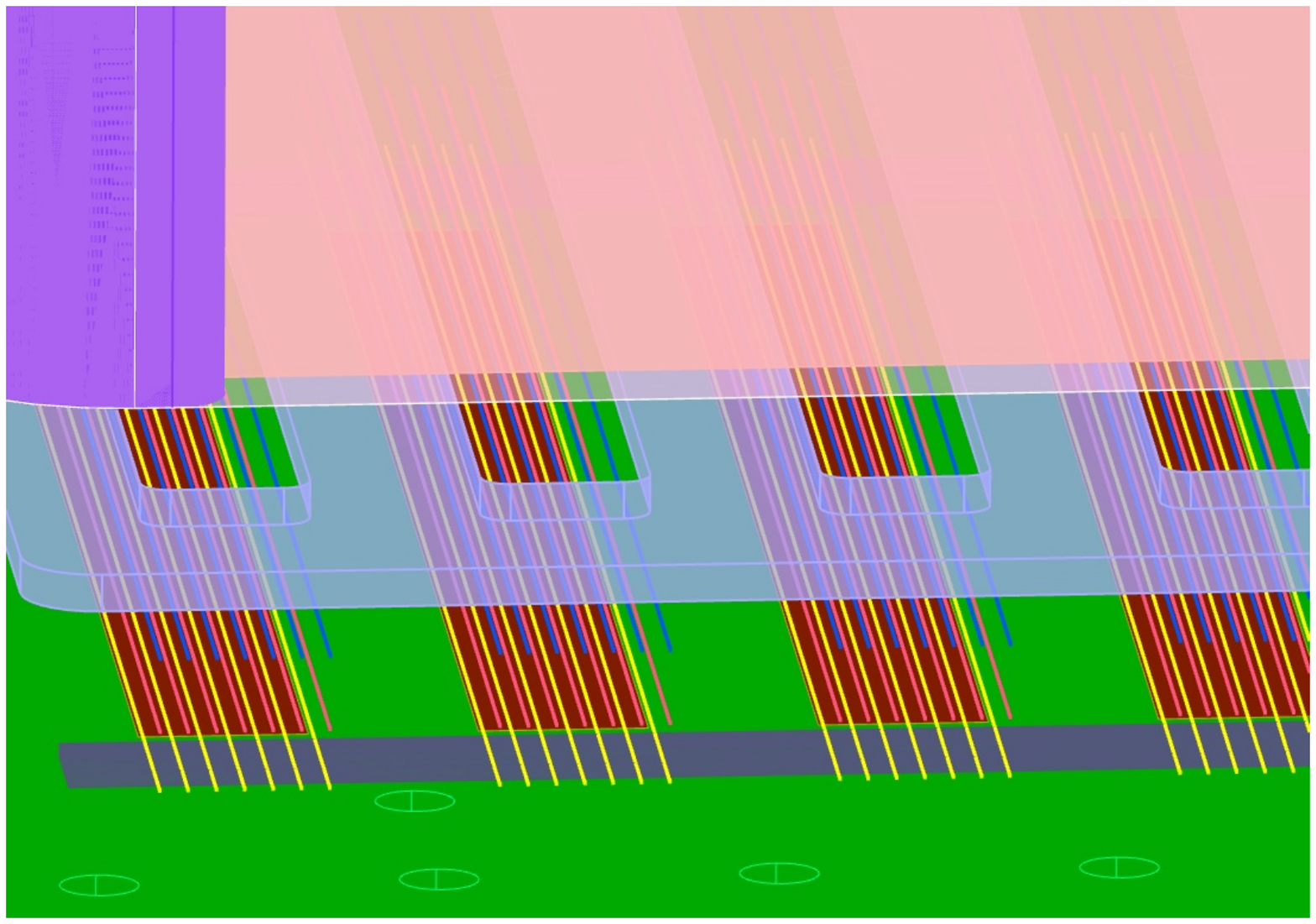}
    \caption{
    Top left panel: The removable field cage of the LTT. Top right panel: The baseplate of the LTT, showing the geometry of the imprinted readout pads. In this view, the expected track direction is horizontal, i.e.\ the pad rows are vertical. Bottom left: 3D CAD model view of the drift volume enclosed by the field cage and its surrounding gas envelope. Bottom right: Close-up 3D CAD model view of the wire planes: Yellow lines represent the amplification wire plane, red lines represent the zero grid wire plane and blue lines represent the gating grid wire plane. The skirt plane is visible as transparent light blue.
    }
    \label{fig:construction}
\end{figure}

The LTT is a compact TPC with external gas volume dimensions of 132 by 198 by 150  mm$^3$ (width-by-length-by-height). The structural base and all internal circuit planes, such as the base plate, zero grid, gating grid, skirt, field cage base plate and cathode plate, are made of standard PCB material with 2 mm thickness. The drift volume is enclosed by an inner Kapton foil with etched copper strips (field cage) and an outer Mylar foil (gas envelope), which are supported and spaced by 3D-printed corner pillar elements. The Kapton foil used was 20 $\upmu$m with 5 $\upmu$m copper coating 
toward the sensitive volume, which is etched into copper field strips of 1.8 mm width 0.2 mm gaps in between. The outer Mylar gas envelope foil is 30 $\upmu$m thick. The gas return gap between the field cage foil and the gas envelope foil is 4 mm, guided by 3D-printed plastic spacers at the end plates and corners. As mentioned, out of caution a second copy of the chamber was also built with slightly more conservative pad-to-wire distance (1200 $\upmu$m), and for that chamber edition 50 $\upmu$m thick copper plated Kapton foil as field cage. This gives a total material budget of 110 $\upmu$m in the beam direction, and 170 $\upmu$m for the backup chamber (about $0.1\%$ and $0.125\%$ in radiation length). 
The backup chamber was not used in the final setup. The outer Mylar foil defines a gas return volume around the Kapton foil such that the latter is protected from the air infiltration through the field cage Kapton foil. Two-component epoxy adhesive was used to secure and seal mechanical components where permanent bonding was required. The sealing between the PCB base plate and the bottom of the field cage base is achieved using an elastomeric O-ring. This modular arrangement, presented in Fig \ref{fig:construction}, allows the field cage to be removed from the PCB base plate for future maintenance or repair if necessary.
%

The drift cathode is located 150.5 mm from the readout pad plane. The top of a 1 mm thick skirt plane is positioned 19 mm above the readout plane, followed by a gating grid at 12 mm, and a zero grid at 6 mm height from the readout plane, as shown in Fig \ref{fig:construction}. %
The drift cathode plane is defined by a copper layered PCB and is perforated with small gas inlet holes with diameters increasing from the centre towards the edges to promote uniformly distributed gas flow within the drift volume. %
The adjacent field strips of the field cage are connected via precision 10 M$\Omega$ SMD resistors in a divider chain to establish a uniform drift field. By the minimax property of the Laplace equation, the field is expected to be essentially uniform in the active region, and field non-uniformities are only expected close to the mechanical walls positioned roughly 5 mm away from the edges of the sensitive region. %
The so-called skirt electrode is an aperture for drifting electrons, and is a fully copper plated PCB with rectangular holes that match the sensitive area of the readout pads. That helps to maintain field uniformity at the edge of the drift region, and it consumes those drifting electrons, which would end up on an uninstrumented region of the readout plane, thus decreasing the expected anode current. %
The gating grid is made of 70 $\upmu$m Cu:Be wire and %
the zero grid is made of 100 $\upmu$m Cu(60):Zn(40) type bronze wire, both with 70 g tension.

The amplification stage consists of 20 $\upmu$m gold-plated tungsten (4\% Au) sense wires and 100 $\upmu$m Cu(60):Zn(40) bronze field wires in an alternating array with 1.5 mm pitch. The sense wire tension was 19 g, along with field wire tension of 70 g. The wires were wound using a machine with controlled pitch and separately calibrated tension before seating them into the grooves of 3D-printed wire plane holders, ensuring the mechanical precision of the amplifying wire plane. Different printing parameters, including layer thickness and print orientation, were tested to achieve the best available precision for the depths of the grooves holding both the sense and the field wires. The resulting pad-to-wire spacing was found to be consistent within approximately $\pm9$ $\upmu$m across the inspected grooves. The wires were glued into the grooves with the same epoxy used to assemble other detector parts. The wires run along the padrows, perpendicular to the long side of the pads and to the beam axis. %
In this configuration, the drifting electrons undergo avalanche multiplication in the vicinity of the sense wires and the positive ion cloud produced in the avalanche induces a signal on the readout pads, while the nearby field wires serve to shape the electric field. %
For safety considerations, the wires of each padrow are grouped and can be either connected to their respective operational voltage line or to the chamber ground via removable jumpers, so that individual padrows can be disabled in case of a hardware fault.

The instrumented part of the readout plane is divided into rectangular pads 0.8 mm in the transverse direction and 9 mm in the longitudinal direction, arranged in parallel to the beam direction. Each padrow contains 128 pads so that a single front-end card with 128 channels is capable of reading out an entire padrow. There are 10 padrows, spaced by 9 mm in order to increase tracking lever arm, and provide a sensitive area of 102.4 mm (width) by 171 mm (length -- together with the lever arm gaps), 
combined with the drift length of 149.7 mm. The arrangement of the pads on the baseplate is shown in Fig \ref{fig:construction}.

The chamber is operated with an Ar(80\%):CO$_2$(20\%) gas mixture. Through the inlet the gas first enters a pre-distributor volume above the cathode plane before filling the drift volume through perforations, in the analogy of a shower head. Leak tightness was verified with a simple bubbler test down to a nominal flow of 0.5 l/h with no measurable leakage.

\begin{figure}[!]
    \centering
    \includegraphics[height=0.35\linewidth]{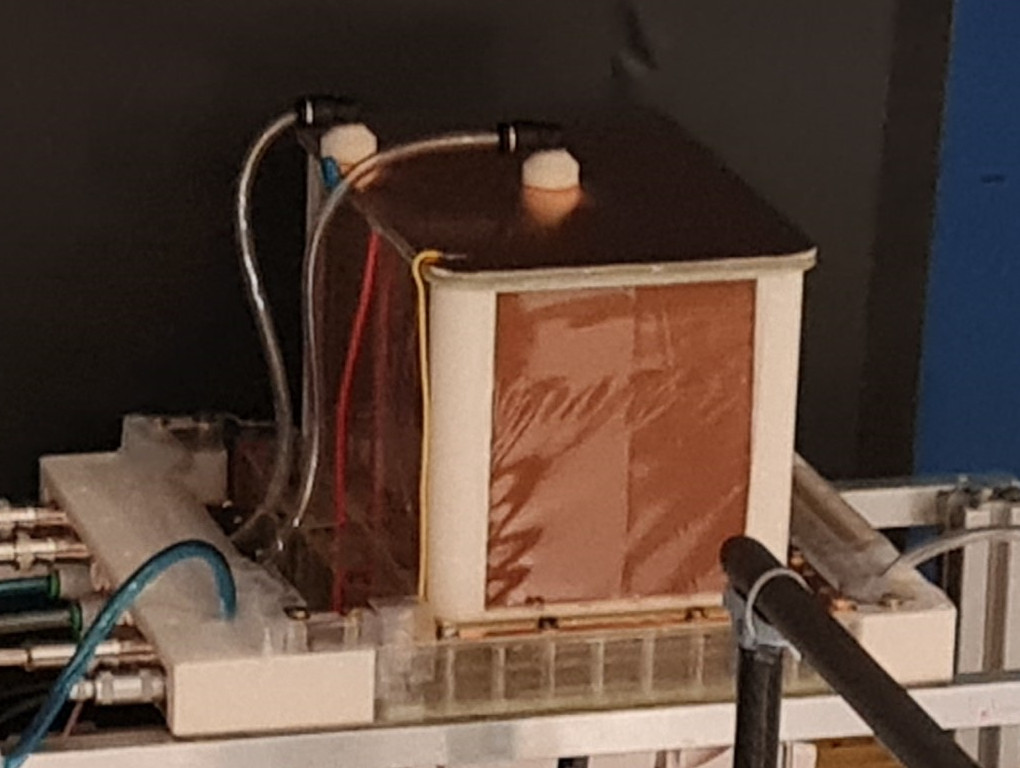}\hspace*{0.05\linewidth}
    \includegraphics[height=0.35\linewidth]{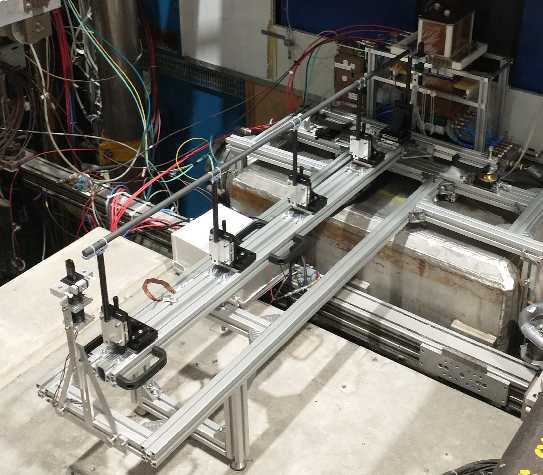}
    \caption{
    The photos of the LTT detector in the final installation position.
    Left panel: The closeup of the LTT, with the target out. Right panel: The LTT, together with the full target installation.
    }
    \label{fig:photos}
\end{figure}

The final assembly, along with the target installation, is seen in Fig~\ref{fig:photos}.
The design parameters are summarised in Table \ref{tab:dimensions}.
\begin{table}[!ht]
    \centering
    \caption{Design parameters of the LTT. Volumes are given in terms of width (padrow direction) $\times$ length (beam direction) $\times$ height (drift direction). Similarly, areas are given in terms of width $\times$ length.}
    \label{tab:dimensions}
    \vspace{1em}
    \begin{tabular}{r|l} \hline
        Tracking volume &                                           102.4 $\times$ 171 $\times$ 150.5 mm${}^{3}$ \\
        Number of pad rows &                                        10 \\
        Number of pads per padrow &                                 128 \\
        Pad width $\times$ length &                                 0.8 mm $\times$ 9 mm \\
        Gap between padrows &                                       9 mm \\
        Drift length &                                              149.7 mm (deployed) and 149.3 mm (backup) \\
        Sense Wire &                                                20 $\upmu$m Au(4\%) coated W, tension 19 g, Luma Metall AB \\
        Field Wire and Zero Grid &                                  100 $\upmu$m Cu(60):Zn(40), tension 70 g, EDM-TEC Kft \\
        Gating Grid &                                               70 $\upmu$m Cu:Be, tension 70 g, Little Falls Alloys Inc \\
        \makecell[r]{Amplification wire plane \\[-4pt] to pad plane distance} & 800 $\upmu$m (deployed) and 1200 $\upmu$m (backup) \\
        Sense and Field wire pitch &                                3 mm \\
        Sense wire to field wire distance &                         1.5 mm \\
        Number of sense wires per padrow &                          3 \\
        Number of field wires per padrow &                          4 \\
        Zero grid and gating grid pitch &                           1.5 mm \\
        Sense wire potential &                                      +1100 V \\
        Field wire potential &                                      -400 V \\
        Gating Grid potential (open) &                              -392 V \\
        Drift cathode potential &                                   -4000 V \\
        Skirt top to pad plane distance &                           19 mm \\
        Gating Grid to pad plane distance &                         12 mm \\
        Zero Grid to pad plane distance &                           6 mm \\
        Working gas &                                               Ar(80):CO$_2$(20) at 8 l/h flow \\
        Field cage foil &                                           5 $\upmu$m Cu on 20 $\upmu$m Kapton, 50 $\upmu$m (for backup) \\
        Field cage etched strips &                                  1.8 mm Cu strips, 0.2 mm gaps \\
        Gas envelope foil &                                         30 $\upmu$m Mylar \\
        Gas envelope to field cage foil gap &                       4 mm \\
        Gas volume enclosed by field cage &                         120.0 $\times$ 186.0 $\times$ 150.5 mm${}^{3}$ \\
        Gas volume enclosed by gas envelope &                       132.0 $\times$ 198.0 $\times$ 150.5 mm${}^{3}$ \\ \hline
    \end{tabular}
\end{table}

\section{Commissioning and Performance}
\label{sec:performance}

The detector performance was evaluated during commissioning and verified during data taking in both beam-only and high-multiplicity conditions. The initial commissioning checks showed no problematic behaviour related to faulty components and no leakage current was observed on the connected HV channels. The first operational tests were performed at the previously established working point without a target in place, with only the particles of the 120 GeV/c beam passing through. In this setup, clear tracks were visible in the online EventBrowser display, confirming that the detector was functioning as expected. 

Subsequently, a dedicated HV scan was performed, on both the sense wires and the field wires, to determine the gain curves from the per-spill anode current measured by high-sensitivity nanoampmeters connected to the corresponding channels. The gain increased exponentially with the sense wire voltage, with a characteristic voltage scale of 49.11 V, and similar increase was observed with the field wire voltage, with characteristic scale of 251.15 V. 
The gating grid voltage was also verified through a voltage scan, and the point of maximum transparency was found at approximately -392 V, in agreement with calculations from the resistor chain design.

\begin{figure}[!]
    \centering
    \begin{minipage}{0.5\textwidth}
        \includegraphics[width=\linewidth]{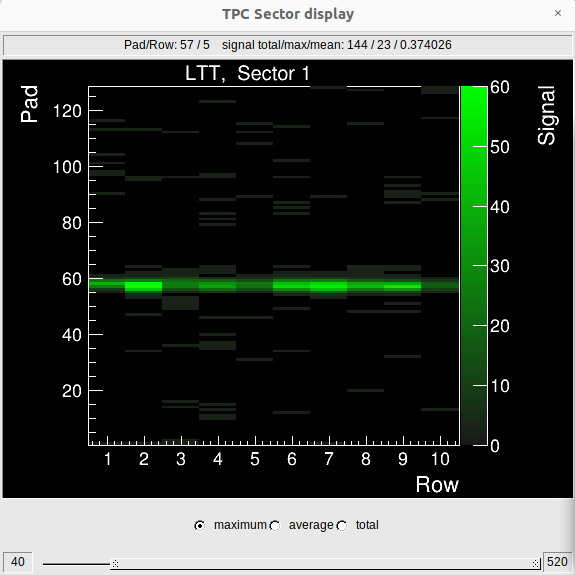}
    \end{minipage}
    \hfill
    \begin{minipage}{0.49\textwidth}
        \includegraphics[width=\linewidth]{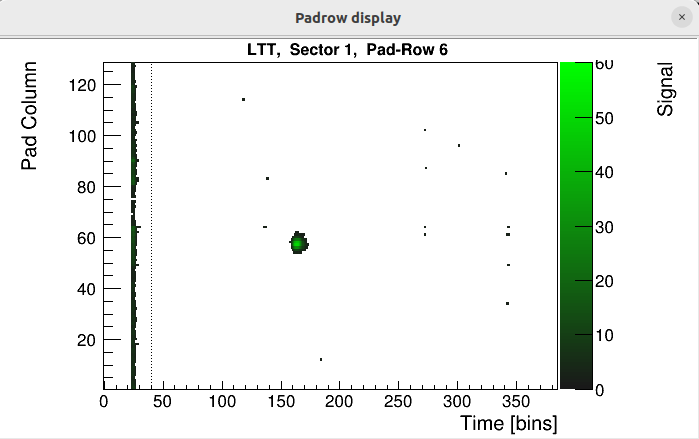}
        \vspace{0.5em}
        \includegraphics[width=\linewidth]{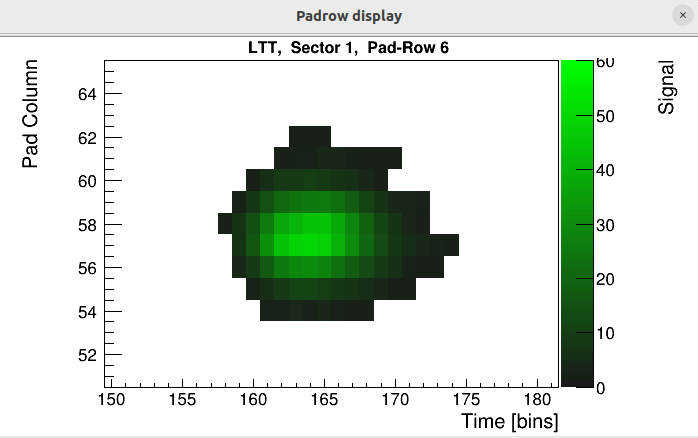}
    \end{minipage}\\
    \vspace*{6mm}
    \begin{minipage}{0.55\textwidth}
        \includegraphics[width=\linewidth]{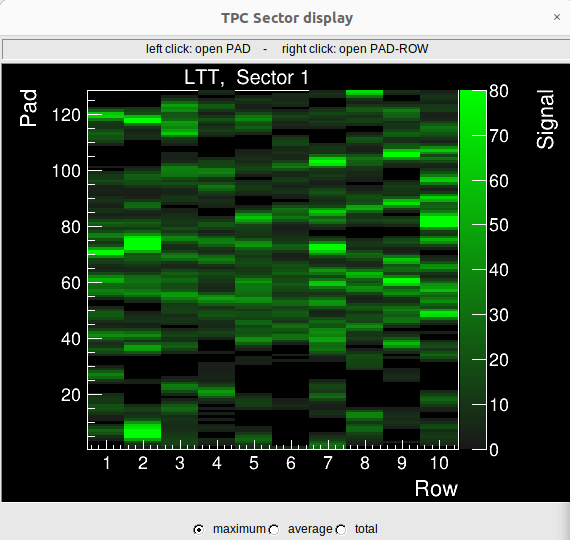}
    \end{minipage}
    \hfill
    \begin{minipage}{0.44\textwidth}
        \includegraphics[width=\linewidth]{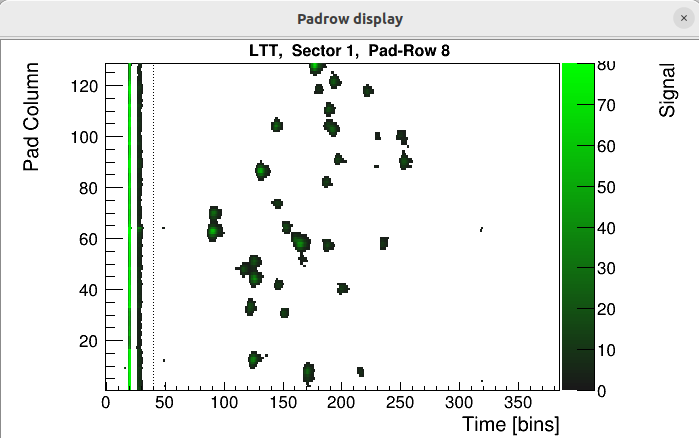}
        \vspace{0.5em}
        \includegraphics[width=\linewidth]{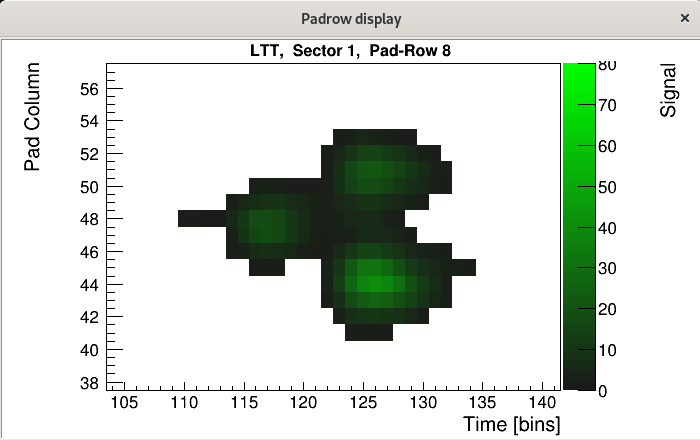}
    \end{minipage}
    \caption{
    The raw data display of the LTT chamber.
    Top left panel: the raw data display of a typical single-particle (beam only) test run event, with the drift time direction projected out. Top right panels: the pad versus drift time slice of the same raw event, along with a zoom on a typical single-particle track cluster. The particle crossing is clearly seen along with its cluster profile.
    Bottom left panel: the raw data display of a typical event during physics data taking containing a large number of tracks, with the drift time direction projected out. Bottom right panels: the pad versus drift time slice of the same raw event, along with a zoom on a typical merged cluster of three close particle tracks. The particle crossings are clearly seen along with their cluster profiles.
    At early time slices, a Dirac-delta-like signal is seen, caused by the image current of the Heaviside-like opening pulse to the Gating Grid, hence the apparent vertical line.}
    \label{fig:raw-events}
\end{figure}

When the detector was subsequently exposed to a higher particle rate with a temporary aluminium target placed roughly 30 cm away, the anode current increased significantly and occasional discharges were observed. In order to protect the chamber in high-multiplicity environment, the operating point was retuned to a lower, more stable configuration, and later fine-tuned with the long carbon target in order to optimize signal strength for tracking and beam rate for data quantity. In the final configuration used for data taking, the cathode voltage was kept at -4000 V, the sense-wire voltage was set to +1100 V, and the field wire voltage was set to -400 V. Reducing the field wire voltage reduced the local electric field on the field wire surfaces, which suppresses discharge initiation from the ejected electrons from the field wire surfaces. This improved stability of the chamber also under high particle flux conditions. The resulting reduction in gain was compensated by the increase in the voltage applied on the sense wires. This configuration was stable over the remaining data-taking period without persistent instabilities or hardware failures observed. The chamber provided physics quality data under frequent beam spills. Raw event displays from the SHINE EventBrowser is shown for both beam-only and target-running conditions in Figures \ref{fig:raw-events}.

\begin{figure}[!ht]
    \centering
    \includegraphics[width=0.8\linewidth]{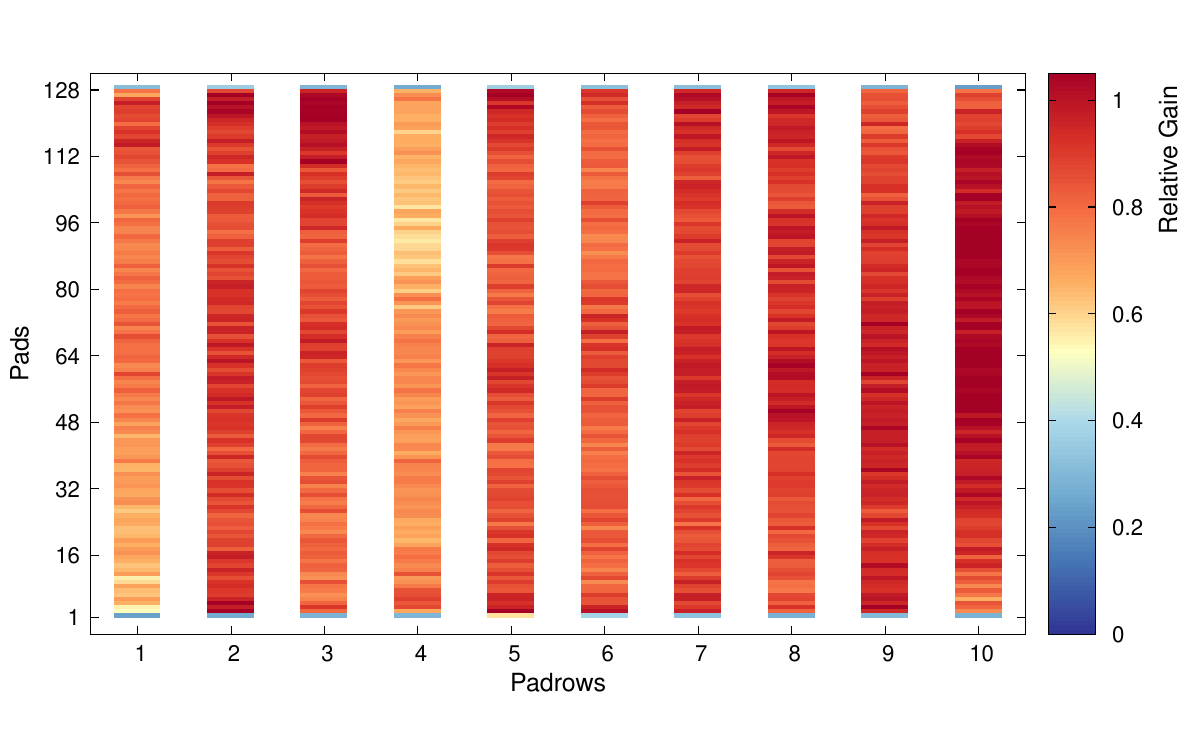}
    \caption{The relative gain map of the LTT sensor pad channels, obtained via equalizing MIP responses across the detector. The gain variation is dominated by the gain variation of the readout FEE channels.}
    \label{fig:gainmap}
\end{figure}

The gain behaviour was confirmed by reading the measured anode current during spills at various sense and field wire voltages, using open gating grid and beam only data (i.e.\ without target), which provides a single-particle crossing at a time. After determining and subtracting the value of the dark anode current, the remaining anode current was converted into an effective absolute gain using the known beam particle rate and the expected primary ionization of approximately MIP-like beam particles in the Ar(80):CO${}_2$(20) gas mixture of the detector. At the established working point, the gain was found to be approximately $6\times 10^{3}$-fold multiplication. The uniformity of the detector response was investigated using target-in setting (i.e.\ with the entire volume of the chamber illuminated by particles): for track-associated clusters the median total charge for each readout channel was calculated and normalized to the global detector median value. The resulting relative gain map is shown in Fig.~\ref{fig:gainmap} and indicates a generally uniform response across the active area.

In the high-multiplicity target-in data, the Landau distribution, corresponding to the maximum ADC value per cluster, had a most probable value of about 9-10 ADC, which allowed for robust track reconstruction while keeping the detector below saturation. The electronic noise of the NA61/SHINE readout chain is of order 0.5-1 ADC, which yields a comfortable signal-to-noise ratio for cluster finding. 

\begin{figure}[!]
    \centering
    \includegraphics[width=0.5\linewidth]{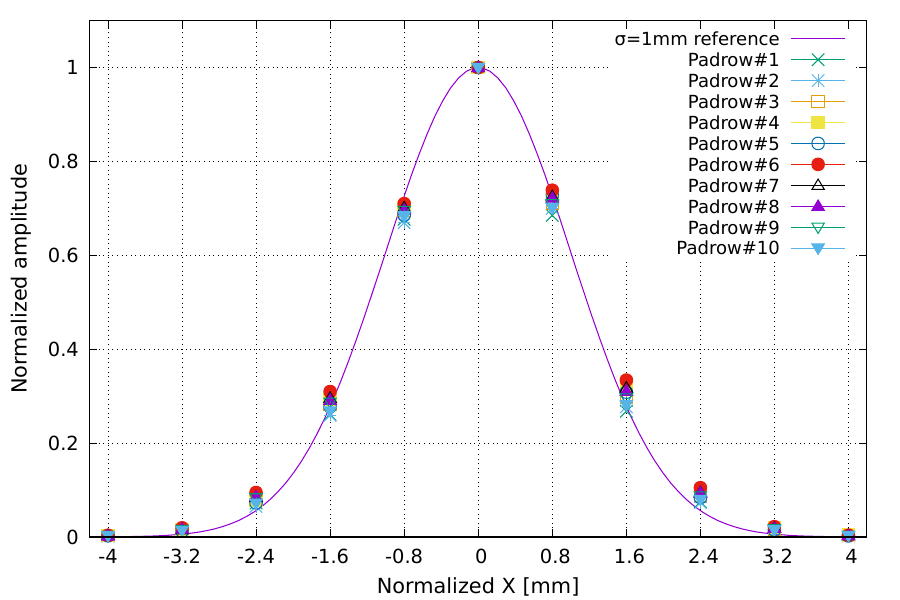}\\
    \includegraphics[width=0.5\linewidth]{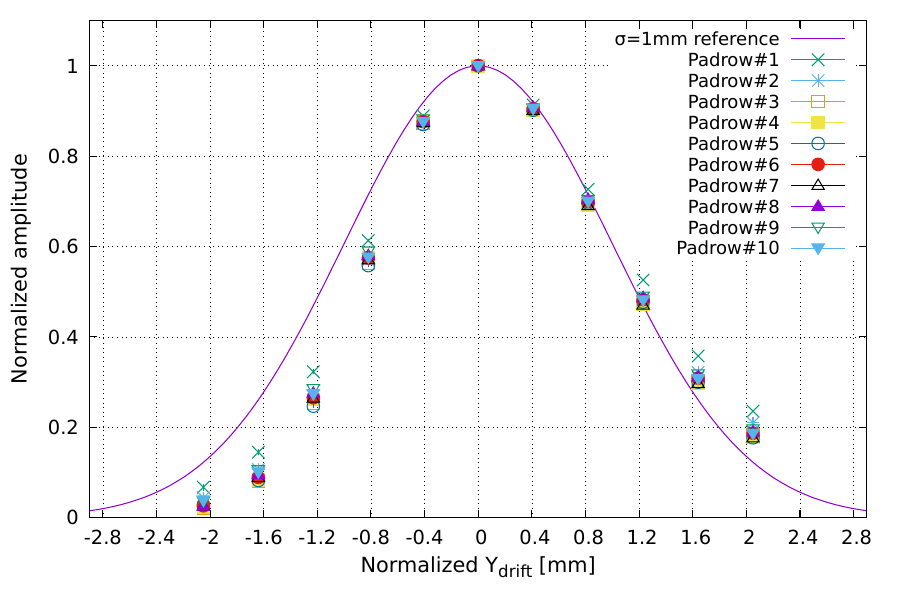}\includegraphics[width=0.5\linewidth]{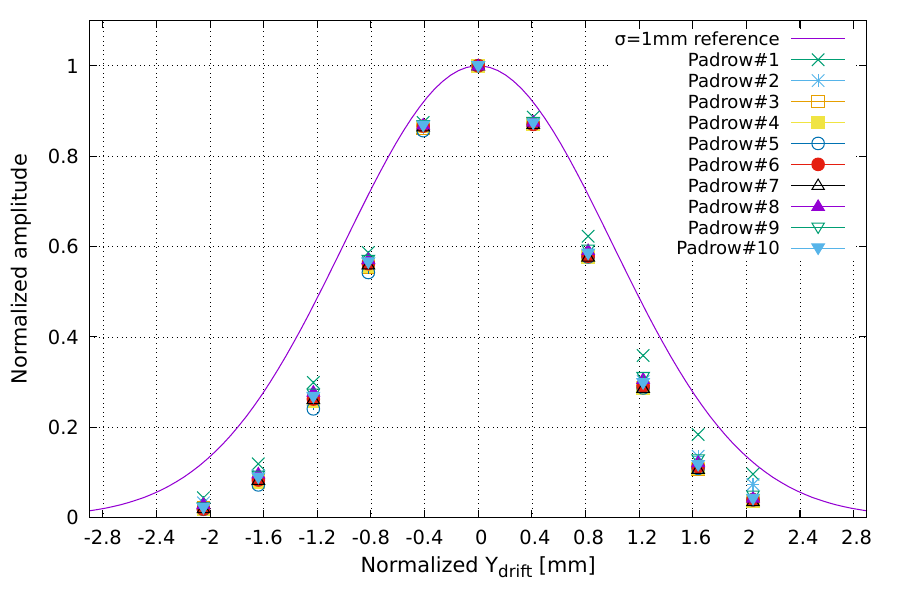}\\
    \vspace*{4mm}
    \includegraphics[width=0.5\linewidth]{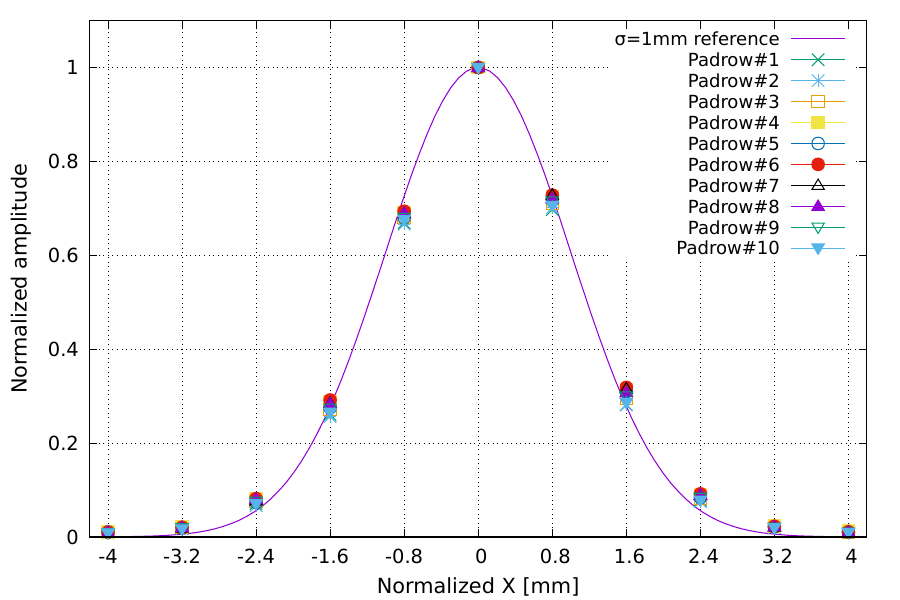}\\
    \includegraphics[width=0.5\linewidth]{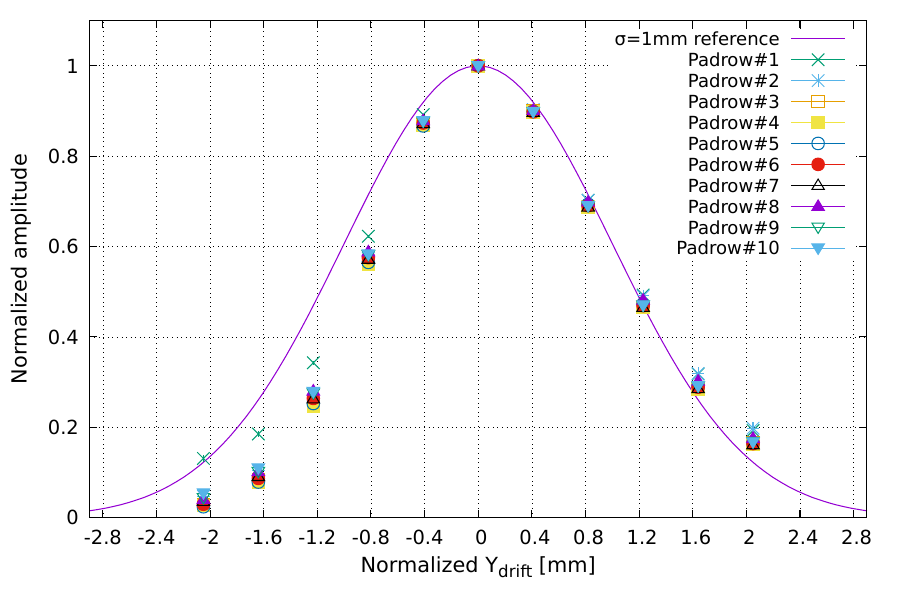}\includegraphics[width=0.5\linewidth]{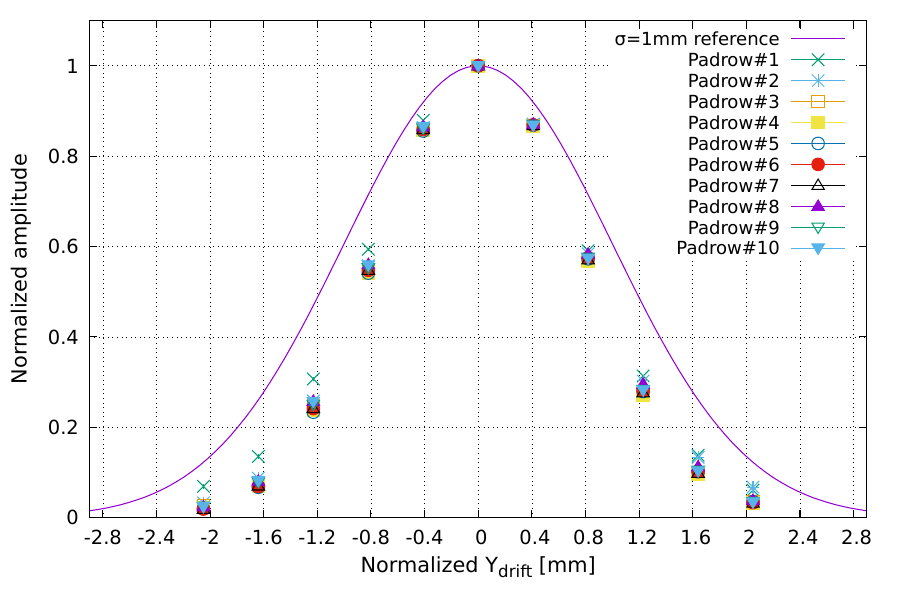}
    \caption{
    The particle track cluster profile shapes along the pad and drift time direction as recorded in 2024 for $120\,\mathrm{GeV/c}$ proton beam, for target-out calibration runs (beam-only) and target-in runs (physics configuration, using the so-called long graphite target).
    First row from top: Normalized average cluster profile in the pad direction, as seen by the adjacent padrows, for beam-only runs (single-particle track per event). Second row from top: In the same configuration, the normalized average raw cluster profile in the drift direction, before and after Wiener filtering was applied to the signal shape.
    Third and fourth rows from top: the same study repeated for physics runs (large number of tracks per event).
    }
    \label{fig:ltt}
\end{figure}

The cluster-shape was studied in both the pad direction and the drift direction, using only clusters fitted with tracks. The cluster profiles were normalized to unity and compared to a Gaussian reference curve with $\sigma = 1$ mm. The analysis was performed separately for beam-only events and for high-multiplicity target-in events. Results are shown in Fig~\ref{fig:ltt}.

In the pad direction, the measured cluster profile is shaped by the combined effects of transverse diffusion, the readout segmentation and charge sharing between neighbouring pads. In the drift direction the sampling is finer because of the 50 ns time bins which correspond to 0.41 mm width per bin, based on the approximated drift velocity from earlier measurements. The raw drift time direction profile is initially asymmetrically broadened by electronics shaping effects and ion-tail effects. After deconvolving these using Wiener filtering, the drift time direction profile becomes symmetric. The observed cluster shapes show an anisotropic profile on the pad - drift plane, with broader extent in the pad direction. This behaviour is consistent with the expected diffusion effects, moreover the transverse width has not been corrected explicitly for the influence of the pad response function.

\begin{figure}
    \centering
    \includegraphics[width=0.5\linewidth]{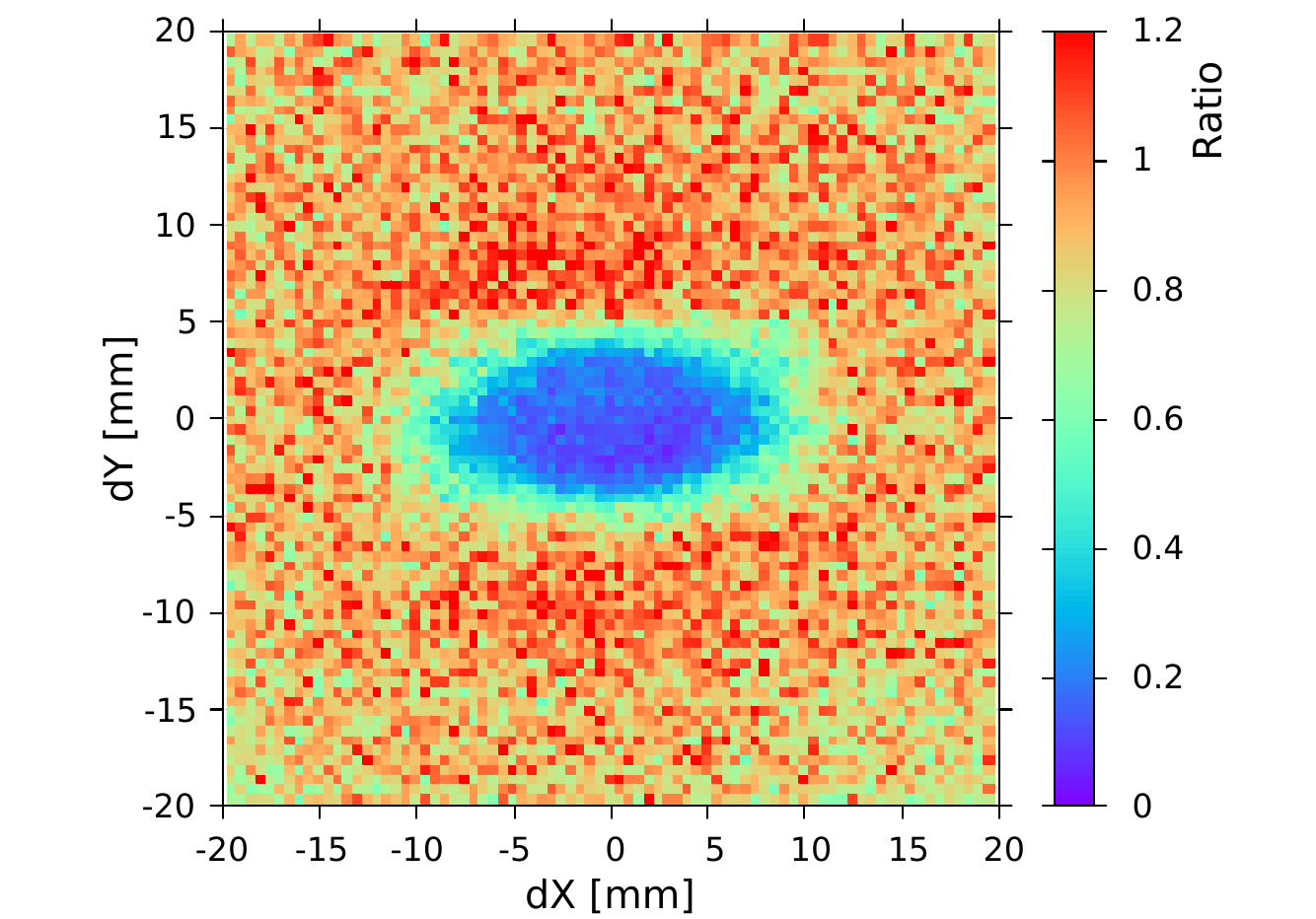}\includegraphics[width=0.5\linewidth]{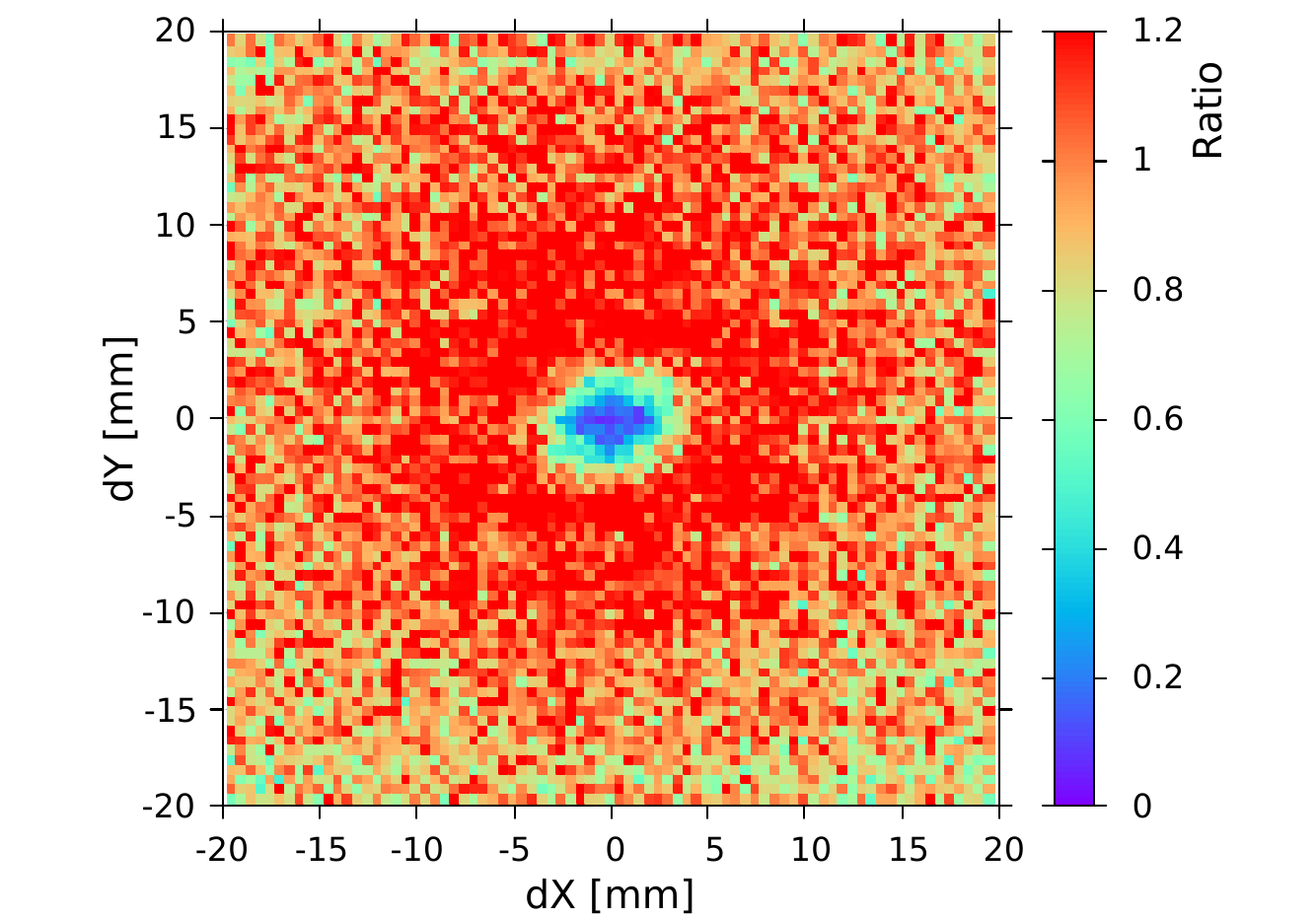}
    \caption{Ratio of the cluster separation distribution in same-event and mixed-event combinations as a function of dX and dY, where dX and dY denote the cluster centroid separation in the pad and drift directions, respectively. The size of the dropped yield region at the middle of the figure quantifies the finite two-particle resolution capability of the detector on the padrow planes, at the cluster finding level. The not exactly circular shape of that region reflects the slight difference in the signal collection processes along the pad ($X$) and the drift ($Y$) directions. Left panel: cluster separation using naive clusterization algorithm. Right panel: cluster separation using the watershed clusterization algorithm, capable of deconvolving partially overlapping clusters.}
    \label{fig:fdxdyratio}
\end{figure}

The two-particle resolution scale of the currently deployed reconstruction was estimated by the ratio of a two-dimensional distribution of centroid separation of tracked clusters in pad and drift directions, obtained from same-event and mixed-event combinations. As Fig.~\ref{fig:fdxdyratio} shows, a drop in the ratio is observed around the origin, which forms an approximately elliptical region extending to approximately 7.4 mm in the pad direction and 3.5 mm in the drift direction (left panel), quantifying the two-particle resolution of a single padrow plane. These values were obtained with the naive cluster finding algorithm, and thus basically reflect the characteristic size of a cluster footprint. Keeping in mind the pad pitch of 0.8 mm and the effective drift sampling of 0.41 mm per time bin, these values correspond to roughly nine reconstruction pixels in both directions. The pertinent results, obtained with a naive cluster finding algorithm were compared to an improved cluster finding, using the so-called watershed algorithm, capable of deconvolving partially overlapping clusters (right panel). As seen, this improves the cluster separation to approximately 2.4 mm in the pad direction and 1.8 mm in the drift direction. Further improvement can be expected if in addition, cluster deconvolution involving tracking interpolation will be invoked, pushing the separation down toward the limit of single pad width and timeslice scale.


\section{Concluding remarks}
\label{sec:conclusion}

In this paper the long-target tracker (LTT) detector of the NA61/SHINE experiment at CERN was described. The pertinent detector was constructed in order to support the NA61/SHINE data taking for long-baseline neutrino beam experiments. In such data taking scenarios, replicas of the production targets (so-called long-targets) of the neutrino beamline experiments are used, and for such applications, a sub-millimeter two-track resolution was necessary. In order to keep the expenses and integration R\&D time to an appropriate minimum, the existing TPC readout front-end electronics had to be used. In order to meet the above requirements, a small volume (${\sim}10\times10\times10\,\mathrm{cm}$) TPC chamber was constructed, with a micropattern-inspired gas amplification stage, the so-called close-cathode chamber (CCC). In addition, as a safety measure for tagging the out-of-time particle background, the drift direction was chosen to be opposite to the existing TPC tracker system (tandem-TPC concept).

As a primary objective, we have demonstrated that this TPC solution with a CCC amplification and readout is capable of producing particle track clusters with sub-millimeter sizes. This lightweight solution can be generally an option for TPC tracker based experiments, needing a high granulation volume-readout additional tracking station, at a relatively modest cost and a short R\&D time.

\section*{Acknowledgements}

We thank to the members of the REGARD gaseous R\&D group at the Wigner RCP, 
moreover for the support and cooperation from the members of the 
NA61/SHINE Collaboration at CERN, in particular to Ivan Pidhursky and 
Amelia Camino.

This work was supported by the Hungarian Scientific Research Fund 
(NKFIH K138136-K138152, FK-135349, TKP2021-NTKA-10, 2025-1.1.5-NEMZ\_KI-2025-00003, NKKP-154920).
Detector construction and testing was completed within the Vesztergombi 
Laboratory for High Energy Physics (VLAB) at HUN-REN Wigner Research Centre for Physics.


\bibliographystyle{JHEP}
\bibliography{references}

@PREAMBLE{
 "\providecommand{\noopsort}[1]{}"
 # "\providecommand{\singleletter}[1]{#1}%"
}

@article{abgrall2014,
    author = "Abgrall, N. and others",
    collaboration = "NA61",
    title = "{NA61/SHINE facility at the CERN SPS: beams and detector system}",
    eprint = "1401.4699",
    archivePrefix = "arXiv",
    primaryClass = "physics.ins-det",
    reportNumber = "CERN-PH-EP-2014-003",
    doi = "10.1088/1748-0221/9/06/P06005",
    journal = "JINST",
    volume = "9",
    pages = "P06005",
    year = "2014"
}

@article{afanasiev1999,
    author = "Afanasiev, S. and others",
    collaboration = "NA49",
    title = "{The NA49 large acceptance hadron detector}",
    reportNumber = "CERN-EP-99-001, CERN-EP-99-01, CERN-EP-99-1",
    doi = "10.1016/S0168-9002(99)00239-9",
    journal = "Nucl. Instrum. Meth. A",
    volume = "430",
    pages = "210--244",
    year = "1999"
}

@article{varga2013,
    author = "Varga, Dezs{\H{o}} and Kiss, G{\'a}bor and Hamar, Gerg{\H{o}} and Benc{\'e}di, Gyula",
    title = "{Close cathode chamber: Low material budget MWPC}",
    doi = "10.1016/j.nima.2012.09.025",
    journal = "Nucl. Instrum. Meth. A",
    volume = "698",
    pages = "11--18",
    year = "2013"
}

@article{ftpc2020,
    author = "Rumberger, Brant and others",
    title = "{The Forward TPC system of the NA61/SHINE experiment at CERN: a tandem TPC concept}",
    eprint = "2004.11358",
    archivePrefix = "arXiv",
    primaryClass = "physics.ins-det",
    doi = "10.1088/1748-0221/15/07/P07013",
    journal = "JINST",
    volume = "15",
    number = "07",
    pages = "P07013",
    year = "2020"
}

@article{alice2010,
    author = "Alme, J. and others",
    title = "{The ALICE TPC, a large 3-dimensional tracking device with fast readout for ultra-high multiplicity events}",
    eprint = "1001.1950",
    archivePrefix = "arXiv",
    primaryClass = "physics.ins-det",
    doi = "10.1016/j.nima.2010.04.042",
    journal = "Nucl. Instrum. Meth. A",
    volume = "622",
    pages = "316--367",
    year = "2010"
}

@article{T2K:2011qtm,
    author = "Abe, K. and others",
    collaboration = "T2K",
    title = "{The T2K Experiment}",
    eprint = "1106.1238",
    archivePrefix = "arXiv",
    primaryClass = "physics.ins-det",
    doi = "10.1016/j.nima.2011.06.067",
    journal = "Nucl. Instrum. Meth. A",
    volume = "659",
    pages = "106--135",
    year = "2011"
}

@article{DUNE:2015lol,
    author = "Acciarri, R. and others",
    collaboration = "DUNE",
    title = "{Long-Baseline Neutrino Facility (LBNF) and Deep Underground Neutrino Experiment (DUNE)}: {Conceptual Design Report, Volume 2: The Physics Program for DUNE at LBNF}",
    eprint = "1512.06148",
    archivePrefix = "arXiv",
    primaryClass = "physics.ins-det",
    reportNumber = "FERMILAB-DESIGN-2016-02",
    month = "12",
    year = "2015"
}

@article{sauli1999,
    author = {Sauli, Fabio and Sharma, A.},
    year = {1999},
    month = {12},
    pages = {},
    title = {Micro-pattern gaseous detectors},
    volume = {49},
    journal = {Annual Review of Nuclear and Particle Science},
    doi = {10.1146/annurev.nucl.49.1.341}
}

@article{NA61SHINE:2015bad,
    author = "Abgrall, N. and others",
    collaboration = "NA61/SHINE",
    title = "{Measurements of $\pi ^{\pm }$ , $K^{\pm }$ , $K^0_S$ , $\varLambda $ and proton production in proton{\textendash}carbon interactions at 31 GeV/c with the NA61/SHINE spectrometer at the CERN SPS}",
    eprint = "1510.02703",
    archivePrefix = "arXiv",
    primaryClass = "hep-ex",
    reportNumber = "CERN-PH-EP-2015-278",
    doi = "10.1140/epjc/s10052-016-3898-y",
    journal = "Eur. Phys. J. C",
    volume = "76",
    number = "2",
    pages = "84",
    year = "2016"
}

@article{NA61SHINE:2016nlf,
    author = "Abgrall, N. and others",
    collaboration = "NA61/SHINE",
    title = "{Measurements of $\pi ^\pm $ differential yields from the surface of the T2K replica target for incoming 31 GeV/c protons with the NA61/SHINE spectrometer at the CERN SPS}",
    eprint = "1603.06774",
    archivePrefix = "arXiv",
    primaryClass = "hep-ex",
    reportNumber = "CERN-EP-2016-057",
    doi = "10.1140/epjc/s10052-016-4440-y",
    journal = "Eur. Phys. J. C",
    volume = "76",
    number = "11",
    pages = "617",
    year = "2016"
}

@article{NA61SHINE:2018rhe,
    author = "Abgrall, N. and others",
    collaboration = "NA61/SHINE",
    title = "{Measurements of $\pi ^\pm $ , $K^\pm $ and proton double differential yields from the surface of the T2K replica target for incoming 31 GeV/c protons with the NA61/SHINE spectrometer at the CERN SPS}",
    eprint = "1808.04927",
    archivePrefix = "arXiv",
    primaryClass = "hep-ex",
    reportNumber = "CERN-EP-2018-222",
    doi = "10.1140/epjc/s10052-019-6583-0",
    journal = "Eur. Phys. J. C",
    volume = "79",
    number = "2",
    pages = "100",
    year = "2019"
}

\end{document}